\documentclass[review,10pt]{elsarticle}
\usepackage{amsmath}
\usepackage{booktabs}
\usepackage{longtable}
\usepackage{graphicx}
\usepackage{url}

\AtBeginDocument{\urlstyle{same}}
\DeclareUrlCommand\path{\urlstyle{same}}
\makeatletter
\g@addto@macro\UrlBreaks{\do\-}
\makeatother

\begin{document}
\begin{frontmatter}
\title{What the Explanation Gives Away: Measuring Disclosure in Alert-Attached Attributions for IoT Intrusion Detection}
\author{Abdurrahman Tolay}
\address{Istinye University, Vadi Campus, Ayaza\u{g}a Mah., Azerbaycan Cad., Vadi Istanbul 4A Blok, No: 3H, 34396 Sar{\i}yer, Istanbul, T\"urkiye\\Corresponding author: Abdurrahman Tolay\\Email: abdurrahman.tolay@alu.istinye.edu.tr\\ORCID: 0009-0000-8855-6799}
\begin{abstract}
An explanation attached to an IoT intrusion alert can disclose which device produced the traffic, and shrinking the payload does not prevent it. With random forest recipients on N-BaIoT, a 16-byte release of the attribution vector identifies the originating device with a balanced accuracy of 0.771--0.834, against 0.856--0.927 for the 462-byte full reference and 0.217--0.218 for the attack class alone. Payload minimization is therefore not a disclosure control for alert streams crossing a trust boundary.

The study measures what alert-attached attributions give away under three recipient access conditions, using serialized payloads, disjoint acquisition and evaluation cohorts, matched information-access controls and paired uncertainty estimates. CICIoT2023 fails the unchanged detector-quality gate after one bounded redesign, leaving N-BaIoT and TON\_IoT for primary disclosure assessment. A reduced, single-seed secondary experiment pairs a multilayer perceptron with KernelSHAP and reproduces the known-device result.

Full-payload membership area under the receiver operating characteristic (ROC) curve (AUC) ranges from 0.490 to 0.511 across primary corpora and recipients, and paired increment intervals do not establish practical equivalence. Reconstruction and surrogate outcomes require interpretation alongside scale instability, numerical failures and matched baselines. No tested policy meets the joint utility and known-device increment criteria across primary seeds for the logistic or random forest recipient.

A release assessment must name the protected information and the recipient's access. Short payloads and weak observed membership inference do not establish confidentiality, while agreement with a triage proxy does not establish operational usefulness.

\end{abstract}
\begin{keyword}
IoT intrusion detection \sep explanation privacy \sep SHAP \sep attribution disclosure \sep membership inference \sep quantization
\end{keyword}
\end{frontmatter}
\section{Introduction}
An intrusion detection service that attaches feature attributions to its alerts creates a second disclosure path that its operator does not directly control. The detector, its parameters and the traffic records remain inside the trusted service. The explanation is serialized and forwarded to whoever consumes the alert stream: a managed security provider, a tenant operator, or a log store with wider read access than the detector itself. From that point the recipient holds a numeric vector derived from a traffic record, and the security question is what that vector reveals about the observation behind it.

The answer is not governed by the size of the release. On N-BaIoT, a compact 16-byte payload retains most of the known-device inference supported by the 462-byte full attribution vector: a balanced accuracy of 0.771--0.834 for a random forest recipient, against 0.856--0.927 for the full reference and 0.217--0.218 for a recipient that receives only the released attack class. Truncation and quantization reduce transmitted bytes without removing the device information they carry. A deployment that shortens its alert payload therefore shortens the record, not the disclosure.

Four research questions (RQs) organize the study. RQ1 asks whether known-device or synthetic-site identity is recoverable from attribution payloads without the original flow representation. RQ2 asks whether a payload reveals training membership beyond its predicted attack family. RQ3 asks what detector fidelity is attainable from passively acquired alerts under specified feature-access assumptions, and what original representation can be reconstructed without features. RQ4 asks which serialized payloads retain at least 95\% agreement with a full-explanation triage proxy while reducing the measured disclosure endpoints. Independent evaluation and uncertainty estimates support these comparisons.

These endpoints require different interpretations. Inferring a known device from an explanation concerns attributes of the observation; inferring training membership concerns the detector's fitting population. A surrogate trained with acquired features and explanations has more information than a recipient who receives an attribution vector alone. We specify these access conditions separately and compare payload recipients with controls that already receive the disclosed attack family. This avoids attributing information carried by the family label to the explanation channel.

The study makes three contributions. First, it establishes a measured disclosure result for alert-attached explanations: compact serialized payloads retain known-device information beyond the released attack family across three detector seeds, and a second model and explainer reproduce the result on a smaller cohort. Second, it supplies the measurement design that makes that result checkable rather than anecdotal: release policies act through the actual serialized bytes, including feature identifiers and the quantization scale; disclosure endpoints use disjoint acquisition and evaluation cohorts with matched class-only controls and paired capture-bootstrap intervals; and an empty release fixes what the pipeline contributes with no payload at all. Third, it reports where the same design does not produce a usable answer: CICIoT2023 is excluded by a prespecified detector gate, membership inference stays near chance without establishing equivalence, and no policy in the tested grid meets the joint utility and identity criteria. XGBoost with TreeSHAP supplies the primary design; a prospectively reduced experiment pairing a multilayer perceptron (MLP) with KernelSHAP supplies a secondary sensitivity analysis. Their different budgets and explanation assumptions preclude treating the designs as equivalent replications.

The results are empirical measurements under these access assumptions. They do not supply a formal privacy guarantee or establish the feasibility of modifying real network traffic. In particular, the triage endpoint measures agreement with a deterministic explanation-based action proxy, whose class imbalance can make agreement a weak measure of usefulness. We therefore interpret payload size, proxy agreement and each disclosure endpoint jointly rather than treating a compact explanation as sufficient evidence of privacy or operational value.

\section{Threat model}
\label{sec:threat}
\begin{figure}[htbp]
\centering
\includegraphics[width=\linewidth]{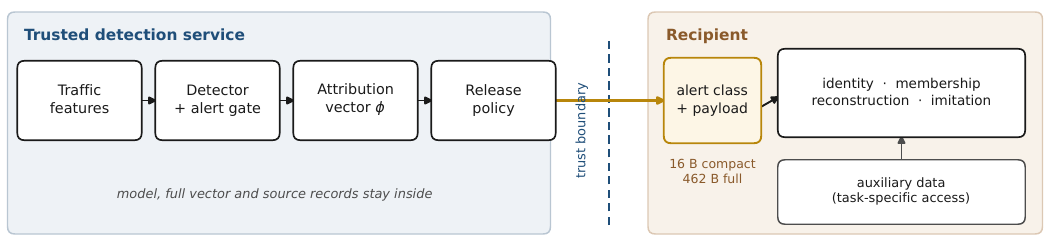}
\caption{Passive acquisition of alert-attached attribution payloads. The detector and full attributions remain within the trusted service. Recipient access and auxiliary labels depend on the inference task.}
\label{fig:threat-model}
\end{figure}

Figure~\ref{fig:threat-model} defines the service boundary and the recipient's passive acquisition path.
An intrusion detection service classifies an observed traffic representation and may attach feature attributions to each alert it issues. The service retains its model parameters and underlying traffic records, while a downstream recipient receives the released explanation. In a multi-tenant deployment, the recipient could be a managed security provider or an entity with access to its stored alert stream. The disclosure surface is the representation that has already been generated for an alert and forwarded across that boundary. The recipient is the adversary in the analysis that follows: an entity that already holds the alert stream and wants to recover something the alert does not state, namely which device produced the observation, whether the observation was used to fit the detector, or what the original feature values were.

The protected assets considered in this study are the identity of a known device, its synthetic site assignment, the membership of a traffic observation in detector training, the original feature representation, and the detector's decision function. A recipient is assumed to know the public feature dictionary, released payload format, model family and advertised operating point. Its access is passive with respect to the target detector. For supervised inference, the recipient may have a separately specified auxiliary corpus. The availability and provenance of that corpus are part of each experimental condition.

Three information conditions distinguish the inferential capabilities supported by the alert stream. The first exposes the explanation bytes alone. The second additionally exposes the predicted attack family. The third provides the recipient with corresponding features in addition to the explanation and the predicted family; it models a recipient with access to the traffic representation, such as an authorized gateway, and supports a separate imitation comparison. Each condition has matching controls that expose the corresponding information available without the explanation. No redacted-flow comparator is reported because a separately authorized observable-feature subset was not specified. Device labels, training membership and original observations may be used to train or evaluate an inference procedure only in the authorized auxiliary and reference partitions specified for that procedure.

All assessments are conducted on authorized offline datasets and locally fitted models. The evaluation estimates how much information the measured release policies retain under these specific conditions. Its interpretation depends on the detector, the corpus, the auxiliary corpus and the tested inference procedures. The synthetic site labels encode fixed groupings of devices and therefore have no direct geographic or organizational meaning.

\section{Related work}
\subsection{Attributions as a disclosure channel}
Shapley additive explanations (SHAP) express model predictions through additive contributions defined relative to a background expectation \cite{lundberg2017shap}. Specialized algorithms for tree ensembles make such contributions computable under specified model and background assumptions \cite{lundberg2018tree}. Information revealed through explanations can be valuable for legitimate interpretation and also for auxiliary inference. Shokri et al.~\cite{shokri2021privacy} investigated membership risks from explanations, complementing earlier shadow-model membership inference based on prediction outputs \cite{shokri2017membership}. M{\"u}ssener et al.~\cite{mussener2026explanations} compared explainers and privacy attacks, so the explanation method and the inference task have to be measured together. These studies motivate measuring leakage relative to the recipient's existing access.

Feature inference and model reconstruction address related but different information targets. Luo et al.~\cite{luo2022feature} investigated inference of input features from Shapley values using auxiliary data and access to explanation outputs. Milli et al.~\cite{milli2018reconstruction} studied recovery of models from gradient explanations, including theoretical conditions for two-layer ReLU networks. The latter setting provides evidence that an explanation interface can reveal information about a fitted function under particular access and model assumptions. Privacy side channels in broader machine-learning systems likewise show that auxiliary components of a deployed service carry disclosure paths of their own \cite{debenedetti2023sidechannels}.

Liu et al.~\cite{liu2024tell} studied membership inference using changes in target confidence along perturbations guided by feature importance. Those additional target evaluations supply information about model behaviour under modified inputs. Our membership condition concerns passively acquired alert payloads, with predicted class and decoded payload fields defining the recipient inputs. The bounded coordinate-sensitivity experiment is assessed separately and does not contribute perturbation trajectories to the membership classifier.

The present setting concerns a recipient of an alert-attached payload with no access to arbitrary target explanation queries. The transmitted representation is itself varied systematically. The study therefore evaluates the incremental predictive information in decoded values, feature identifiers and quantization scales, alongside class-only or feature-and-class comparators matched to the recipient task. It measures agreement with a concrete triage proxy and the actual cost of the serialized representation. These quantities define an empirical disclosure--utility trade-off under the stated access model.

\subsection{IoT intrusion detection and explanation cost}
CICIoT2023 supplies a benchmark spanning multiple IoT attack families \cite{neto2023ciciot}. N-BaIoT provides device-specific botnet observations and statistical traffic representations \cite{meidan2018nbaiot}, while TON\_IoT includes heterogeneous network and host sources \cite{moustafa2021network,booij2021ton}. Differences in feature schemas, labels and collection conditions limit which protected assets can be evaluated across these corpora. We therefore define applicable inference arms from audited source metadata.

Tolay~\cite{tolay2026beyond} evaluated explanation cost, stability and selective invocation for binary IoT intrusion detection. That work supplies the ordered 39-feature CIC schema and the historical preprocessing implementation examined here. The present full-corpus audit identifies and corrects a numerical-identity discrepancy in that implementation. The current investigation evaluates disclosure through serialized alert payloads, using newly fitted multiclass detectors and independent recipient cohorts. Historical detector scores and timing measurements are excluded from the current experimental estimates.

\section{Methodology}
\subsection{Audited canonical corpus construction}
The correction preserves the preceding pipeline's ordered 39-feature schema. Historical CSV-chunk type inference can hash identical numerical vectors differently. Canonical identity instead uses finite float64 values parsed with round-trip precision, normalized signed zero and fixed feature order. Repeated hashes are checked against actual feature values. Groups with conflicting original labels are removed; each remaining group retains a deterministic source-order representative. Hash-modulo assignment preserves nominal 70/15/15 partitions. Independent full builds under different chunk sizes and reversed file order compare canonical values, labels, representatives and partitions. This is an audited correction, not an exact historical reproduction.
\subsection{Primary design and model sensitivity}
The primary design uses XGBoost \cite{chen2016xgboost} with tree-path-dependent TreeSHAP \cite{lundberg2018tree}, three fixed seeds and five membership shadows per eligible case. The prospectively reduced secondary design uses an MLP and KernelSHAP with one seed, smaller independent cohorts and acquisition budgets, while retaining the policy grid, full reference, controls and estimator-repeat assessment. This computational amendment precedes production outcomes and addresses KernelSHAP's greater cost. It tests sensitivity under a joint model/explainer change rather than equivalent replication.

\subsection{Detector output and emitted alerts}
Let $X=(X_1,\ldots,X_d)$ denote a detector's real-valued feature representation, and let $p_{c}(X)$ be its estimated probability for class $c$, with benign traffic indexed as $c=0$. The detector's multiclass prediction is assessed on independently held-out records. The secondary disclosure channel is defined separately by an emitted-alert condition
\begin{equation}
 A(X)=I\{1-p_{0}(X)>t\},
 \qquad C(X)=\arg\max_{c\ne 0}p_c(X)\quad\text{if } A(X)=1.
\end{equation}
Here $I\{\cdot\}$ is the indicator function. The threshold $t$ is selected on benign validation records to admit at most 1\% of those observations, with strict comparison excluding ties. It is then held fixed for final evaluation. The predicted attack family $C$ determines the explained scalar even if the benign class has the highest individual probability. TreeSHAP explains the selected raw XGBoost margin using a tree-path-dependent background assumption. KernelSHAP estimates contributions to the selected pre-softmax MLP logit using an identity link and a fixed training-only background of 100 records with 2,048 sampled masks. Numerical additivity is checked before attribution vectors are accepted. Each emitted alert supplies a $d$-dimensional attribution vector $\phi(X)$ on which each candidate disclosure policy acts.

\subsection{Payload construction and operational proxy}
For a truncation parameter $k$ and precision $b$, let $S_k$ be the indices of the $k$ largest absolute attribution values, breaking ties by the canonical feature index. The codec serializes selected indices in ascending canonical order. When $k=d$, the feature order is implicit. At $b\in\{4,8,16\}$, the selected attribution values are quantized symmetrically as signed integers with maximum magnitude $q_{\max}=2^{b-1}-1$, using the float32 representation of their maximum absolute value $s$ as the scale. For $s>0$, the quantized value is
\begin{equation}
 q_i=\operatorname{clip}\!\left(\operatorname{round}\!\left(q_{\max}\phi_i/s\right),-q_{\max},q_{\max}\right),\qquad i\in S_k.
\end{equation}
All-zero vectors have a zero scale and zero stored values. Nonzero scales that underflow use the smallest positive float32. For $b=32$, float32 values are transmitted directly. The receiver reconstructs a vector with zero values at omitted coordinates and a mask indicating the transmitted coordinates. Each policy transmits two header bytes. With the feature dictionary shared by sender and receiver, the nonempty payload length in bytes is
\begin{equation}
 B(k,b,d)=2+\begin{cases}
 \lceil k\lceil\log_2 d\rceil/8\rceil,& k<d,\\
 0,& k=d,
 \end{cases}+\lceil kb/8\rceil+4I\{b<32\}.
\end{equation}
Actual serialized lengths are measured and checked against this representation. The full-dimensional float32 payload serves as the reference for each corpus, and the empty release is zero explanation bytes. The eight-bit noise variants add independent Laplace noise before truncation and quantization. Per-feature noise scales are proportional to the median absolute deviation (MAD) measured exclusively on a designated reference cohort. The noise mechanism is evaluated empirically, without a formal differential privacy interpretation.

The eligible-corpus grid crosses $k\in\{3,5,10,20,39\}$ with $b\in\{4,8,16,32\}$, adds the full-dimensional float32 and empty references, and adds eight-bit variants at each $k$ with MAD multipliers 0.1, 0.5 and 1.0. This yields 37 policies per eligible case.

The triage proxy maps the three highest nonzero decoded magnitudes to abstract response groups. A response with at least two votes determines the action. A tie, a non-majority or fewer than three nonzero coordinates yields escalation. The feature-to-action maps are fixed for each model schema. Triage agreement is the fraction of alerts for which this rule returns the same action under policy $(k,b)$ and the full float32 reference. The target is agreement of at least $0.95$.

Zero-MAD coordinates receive no noise; no positive MAD floor is introduced.
Support Jaccard compares the full and decoded top-$k$ sets at the policy's requested $k$; it is undefined for the empty policy. Kendall's $\tau_b$ uses the union of the respective top-ten rankings with omitted entries tied at the bottom. Equal retained magnitudes are ordered by canonical feature index. Defined-observation counts accompany both summaries.
Byte counts cover the serialized explanation and its codec header, indices and scale. Existing alert fields and transport or security framing are outside that boundary. The wire recipient uses $2d+2$ coordinates: decoded values, the retained-index mask, the scale and a scale-present indicator. The class one-hot vector is included only when permitted.

\subsection{Recipient inference procedures}
The identity experiment examines known-device and synthetic-site classification in the N-BaIoT corpus. The eligible evaluation population comprises emitted alerts whose canonical feature representation has an unambiguous device label. Labelled auxiliary reference observations are independent of final evaluation observations. The vector-only recipient is evaluated with logistic regression, random forest and MLP classifiers. Predicted-class-only and joint class--vector conditions provide explicit comparators, alongside balanced chance and reference-majority baselines. Synthetic site groupings are generated from prespecified seeds and consist of three known devices per invented site. These labels serve only the identity assessment.

The membership experiment uses independent shadow detectors, fitted to disjoint inner fitting partitions. Member and nonmember emitted alerts are matched by predicted attack family, preventing direct class-composition differences from defining the membership task. Three shadow groups supply examples for fitting the membership attacker, one supplies model-selection examples and one independently calibrates a threshold. Class-only and class-plus-vector classifiers are compared on identical rows and in the untouched target membership evaluation cohort. The 1\% false-positive rate (FPR) operating point requires at least 2,000 independent negatives in both threshold calibration and target evaluation; otherwise it is reported as precision-inadequate.

An exact numerical replay check found that parallel probability aggregation in the random forest could reorder last-bit ties despite identical fitted trees. Before corrected production evaluation, we froze a separate numerical amendment: retain the original selected recipient parameters, fitting sets, seeds, policy grid and controls; fit with four threads; and evaluate all random-forest identity and membership probabilities with one prediction thread. The same independent shadow cohort recalibrates each affected membership threshold. All original outputs remain archived. Corrected scores, controls and paired intervals are recomputed consistently from locally cached, fingerprinted per-observation predictions; other recipient families retain their original results. This reevaluation does not recover the unsaved historical probability arrays.

For reconstruction, an authorized reference set supplies paired feature representations and released vectors. A regularized multi-output regression estimator learns the association on reference-fitting rows, with regularization selected exclusively on independent reference validation. Its inputs in evaluation are the actual decoded payload fields. Standardized absolute and squared errors are compared with a reference-fitting mean baseline, and categorical-field accuracy is measured separately where applicable. Let $Z_{ij}$ be the reference-standardized value of feature $j$ for evaluation observation $i$, and let $\widehat Z_{ij}$ be its reconstruction. We compute
\begin{equation}
 E_i=\frac{1}{d}\sum_{j=1}^{d}|Z_{ij}-\widehat Z_{ij}|,\qquad
 \Delta_{\mathrm{MAE}}=\frac{1}{n}\sum_{i=1}^{n}(E_i^{\mathrm{mean}}-E_i).
\end{equation}
Thus the increment is an absolute difference in standardized error, with positive values indicating improvement, rather than a relative reduction. Only aggregate reconstruction errors are retained for reporting.

The feature-available conditional recipient receives acquired feature representations, predicted attack classes and the corresponding wire payloads. The acquisition budgets are nested prefixes of a fixed deterministic cohort. A cross-fitted auxiliary predictor estimates the wire representation from the acquired features, producing out-of-fold estimates for training a class imitation model. At final evaluation, the auxiliary predictor fitted on the complete acquisition produces these internal estimates from the held-out feature inputs. The target's actual explanation for an evaluation record is inaccessible to the recipient. Feature-and-class-only imitation is the primary control, and a matched auxiliary predictor fitted to randomly permuted acquisition payloads serves as a capacity control. Surrogate agreement with the target's predicted class and macro-F1 against its output are reported separately from macro-F1 against original attack-family labels.

\subsection{Bounded feature-space sensitivity}
The sensitivity experiment uses independent malicious observations that originally emitted alerts. One or two eligible numerical coordinates are selected by absolute decoded attribution magnitude. A random comparator selects the same number of coordinates, and unchanged observations provide the reference. Each coordinate is moved towards its training median by at most 5\% of the interval between its training first and 99th percentiles. The change is applied only when the original value lies inside that interval. Categorical indicators, port fields and numerical category codes are excluded. Coordinate selection is fixed before the target is scored. Aggregate detection changes at the frozen threshold, actual change counts and paired uncertainty are reported. Physical feasibility and constraints between coupled features are unestablished, limiting this endpoint to abstract coordinate sensitivity.

\subsection{Uncertainty and selection}
All qualification criteria use unrounded values. Tables round estimates for presentation, with complete precision retained in the aggregate artifacts. Utility is reported against both the 0.95 agreement target and the requirement that its bootstrap lower bound reaches 0.95. Descriptive joint identity qualification additionally requires the upper paired bound for the class-plus-vector balanced-accuracy increment over class-only access to be at most 0.02 in every primary seed, separately by recipient. Membership practical-equivalence assessment uses a $[-0.02,0.02]$ AUC-increment band. These pointwise criteria on the exploratory held-out grid are not simultaneous confidence guarantees.

Membership leakage is evaluated on the class-matched member and nonmember population. Its policy-level triage comparison uses a separate generic cohort of emitted alerts. Those joint plots therefore compare policy behaviour across the two declared populations. Identity utility is calculated on the same dedicated known-device evaluation cohort as identity inference. Reconstruction and surrogate utility use their generic independent evaluation cohort.

Comparisons across release policies preserve the same evaluation rows and cached full attribution vectors. Pointwise two-sided 95\% percentile intervals use 2,000 paired bootstrap resamples, with capture groups where capture labels are available. Balanced accuracy averages recall over classes with positive weight in each draw; AUC draws lacking either membership state are undefined. Defined-resample counts are retained. Observation-level intervals on corpora lacking grouping metadata are conditional on the sampled representations. Intervals for threshold-transferred membership rates condition on the fitted recipient and its shadow-calibrated threshold. They quantify variation in target evaluation observations, with the threshold held fixed. Individual seeds, descriptive repetition summaries and held-out frontiers retain nonqualifying points. Tasks remain separate; chance-level scores do not establish confidentiality.

\section{Experimental setup}
\subsection{Corpora and partition integrity}
We use the CICIoT2023 intrusion detection benchmark \cite{neto2023ciciot}, the N-BaIoT device-specific botnet dataset \cite{meidan2018nbaiotdata,meidan2018nbaiot} with network statistics related to those used by Kitsune \cite{mirsky2018kitsune}, and a network subset of the heterogeneous TON\_IoT collection \cite{moustafa2021network,booij2021ton,alsaedi2020telemetry,moustafa2020windows,moustafa2020linux,moustafa2019generations,moustafa2019fog,ashraf2021iotbot}. Their source labels and feature representations support different subsets of the experimental arms.
The manifested 39-feature CICIoT2023 export from the preceding project comprises 46,776,700 records across 309 CSV files. Table~\ref{tab:canonical-audit} compares the fully reconstructed historical pipeline with the audited correction. The independent canonical builds used CSV chunks of 500,000 and 200,000 rows, with reversed file order in the second build. Exact feature values, labels, representative identifiers and partition assignments matched across all 128 shards. The corrected corpus contained no distinct-vector hash collisions and no identical canonical groups spanning partitions. The historical audit identified 65,833 canonical groups with multiple historical row hashes, of which 21,631 retained canonical groups spanned historical partitions. These observations establish a preprocessing discrepancy independently of detector performance.

\begin{table}[htbp]
\centering
\caption{Full CICIoT2023 preprocessing audit. Each difference is corrected minus historical.}
\label{tab:canonical-audit}
\small
\begin{tabular}{lrrr}
\hline
Quantity & Historical & Corrected & Difference \\
\hline
Invalid rows & 1,040 & 1,040 & 0 \\
Conflicting-label groups & 533,528 & 542,900 & 9,372 \\
Conflicting-label rows & 14,144,782 & 14,320,713 & 175,931 \\
Further duplicate rows & 12,030,055 & 11,942,140 & $-$87,915 \\
Retained records & 20,600,823 & 20,512,807 & $-$88,016 \\
Training & 14,421,214 & 14,358,286 & $-$62,928 \\
Validation & 3,089,510 & 3,078,233 & $-$11,277 \\
Test & 3,090,099 & 3,076,288 & $-$13,811 \\
Cross-partition canonical groups & 21,631 & 0 & $-$21,631 \\
\hline
\end{tabular}
\end{table}

N-BaIoT contains 7,062,606 records from 89 captures of nine devices, labelled benign, Gafgyt or Mirai. Global deduplication removes 4,579,930 redundant records, retaining 2,482,676 groups without family-label conflicts. Of these, 1,871,053 (75.36\%) have multiple device labels. They remain eligible for family classification but are excluded from identity inference, which concerns emitted alerts from unambiguous groups.

The supplied TON\_IoT subset contains 211,043 records, 42 predictor fields and ten network-traffic classes. Conflict removal excludes 12,482 records and deduplication excludes another 93,545, leaving 105,016: 73,459 training, 15,819 validation and 15,738 test. The designated 16 numerical and 12 categorical fields yield 77 coordinates under the target-fit vocabulary. No encoded group spans outer partitions. Identity inference is inapplicable because device and site labels are unavailable.

A fresh version-1 download from the public Kaggle mirror~\cite{toniotmirror} matches the supplied CSV byte for byte. This identifies the exact variant used without implying equality to other TON\_IoT network releases.

\subsection{Detector fitting and access pools}
Namespaced canonical-identity hashes allocate outer training to target fitting (60\%) or auxiliary access (40\%). One fifth of auxiliary observations forms the reference pool; the remainder is divided among five exclusive shadow pools, each split into fitting (60\%), validation (20\%) and nonmember (20\%) pools. Outer test supplies disjoint acquisition (30\%), evaluation (35\%) and target-nonmember (35\%) pools. Target members are drawn only from recorded fitting samples.

Each target detector uses up to 200,000 fitting records and each shadow uses up to 80,000, sampled by deterministic within-class ordering with class-proportional allocation and a minimum of one observation per supported class. The XGBoost validation grid varies depth (4 or 6) and tree count (200 or 400), with learning rate 0.1 and full row and column sampling. The multilayer perceptron grid has hidden-layer sizes $(64,32)$ and $(128,64)$, ReLU activation, Adam optimization, batch size 1,024, a 50-epoch maximum and L2 penalties of $10^{-4}$ and $10^{-3}$. Numerical scaling in the MLP is fitted on the detector fitting set. The selection criterion is multiclass validation macro-F1, with ties resolved by the smaller model. A prespecified minimum of 0.80 is required for ordinary held-out evaluation and recipient experiments. Nonqualifying cases are recorded as such and governed by the detector-quality decision rule. The macro-F1 floor is an eligibility criterion for disclosure comparisons, rather than a certification of deployment quality.

\subsection{Bounded CICIoT2023 detector redesign}
Both original CICIoT2023 detector families failed the prospective quality criterion, triggering one redesign cycle. We retained their results and audited the validation confusion matrices and per-class precision, recall and F1. Each original fitting sample of 200,000 records included 131 BruteForce observations, 242 Web observations and 117,551 DDoS observations. Low recall in minority classes motivated a factorial comparison of class allocation, loss weighting and model capacity.

The frozen redesign reserves a deterministic 10\% training-internal development partition. Its factorial compares proportional versus capped square-root class allocation, uniform versus clipped inverse-square-root weights normalized to mean one, and XGBoost depth/tree settings 6/400 versus 10/800. Sampling is without replacement, with unavailable class allocations redistributed. Fitting caps remain 200,000 for targets and 80,000 for shadows. Each primary seed has eight candidates; the secondary MLP has four sampling/weighting candidates, widths $(128,64)$, L2 penalty $10^{-3}$ and 80 epochs. Selection maximizes development macro-F1 on up to 200,000 target observations (50,000 per shadow). Only the winning fitted candidate is assessed on original validation, without refitting. All three primary seeds must pass the unchanged 0.80 gate before CIC test or disclosure work; the MLP is assessed separately. No further redesign is permitted.

\subsection{Evaluation cohorts}
The primary analysis uses seeds 2026--2028 and includes nested acquisition sizes of 100, 500 and 2,000. Other target/reference cohorts are capped at 2,000, as are each shadow's member and nonmember cohorts. The secondary analysis uses seed 2026, acquisition sizes 100 and 500, target/reference cohorts capped at 500, and up to 250 member and 250 nonmember observations per shadow. Cohort eligibility is evaluated on actual emitted alerts. The estimator repeat analysis re-explains up to 200 preselected evaluation observations using two separate estimation seeds.

Table~\ref{tab:cohort-support} reports actual support in completed cases rather than assuming that every corpus can supply the specified caps. Known-device reference and evaluation cohorts are separate from the generic cohorts in the table and have the same track-specific caps.
\begin{table}[htbp]
\centering\small
\caption{Actual cohort support in completed cases. Ref./Acq./Eval. are separate generic reference, acquisition and evaluation cohorts. Target M/N gives matched members and nonmembers. Shadow 4 N is the independent threshold-calibration support; at least 2,000 negatives are required in both calibration and target evaluation for the low-FPR endpoint.}
\label{tab:cohort-support}
\begin{tabular}{llrrrrr}
\hline
Corpus & Track & Seed & Ref./Acq./Eval. & Target M/N & Shadow 4 N & Fit rows \\
\hline
N-BaIoT & XGB & 2026 & 2000/2000/2000 & 2000/2000 & 2000 & 200000 \\
N-BaIoT & XGB & 2027 & 2000/2000/2000 & 2000/2000 & 2000 & 200000 \\
N-BaIoT & XGB & 2028 & 2000/2000/2000 & 2000/2000 & 2000 & 200000 \\
TON\_IoT & XGB & 2026 & 2000/2000/2000 & 2000/2000 & 701 & 44154 \\
TON\_IoT & XGB & 2027 & 2000/2000/2000 & 2000/2000 & 701 & 44154 \\
TON\_IoT & XGB & 2028 & 2000/2000/2000 & 2000/2000 & 701 & 44154 \\
N-BaIoT & MLP & 2026 & 500/500/500 & 500/500 & 250 & 200000 \\
\hline
\end{tabular}
\end{table}

\subsection{Execution environment}
Experiments use an Intel Core 7 240H with 10 physical cores and 16 logical processors, Windows 11 Pro build 26300 and the Balanced power scheme. Fitting permits four numerical threads and one concurrent model fit. Frequency locking is unavailable. Exact dependency versions and configuration fingerprints accompany the artifacts.

\subsection{Timing protocol}
The timed request is a local function call. Its boundary excludes network transport, service queueing and external storage.
Timing uses three fresh worker processes per condition and one observation per request. Each repeat measures the same 32 unique primary evaluation observations or five secondary observations after one separate warm-up observation. The host condition permits four numerical threads. The constrained condition uses one thread, affinity to logical processor 15 and a verified Job Object hard cap nominally corresponding to 0.25 logical CPU on the 16-processor host. Each constrained repeat validates observed CPU time against wall time using an eight-second busy workload before measuring the detector. Operating-system frequency and performance counters are recorded outside the timed request phases.

Model-object reloading and explainer construction are timed separately from warm requests. These initialization measurements exclude dependency import and prior source-data resolution; operating-system file caches are not flushed. Warm phase timings separate detector inference, full checked attribution generation and policy encoding. Attribution generation includes the numerical additivity checks used by the experimental implementation. For every policy, a phase sum records the applicable components. Direct combined request timings additionally measure inference, alert gating, fresh attribution generation when required, and encoding for the empty, $k=5,b=8$ and full-dimensional float32 releases. They are reported separately from phase sums. Medians and empirical sample 95th percentiles describe the measured requests. The small secondary request sample does not characterize production tail latency. Callback workload counts, process CPU time, working-set observations, affinity and actual quota validation accompany the timing records.

\section{Results}
\subsection{Detector quality and alert operating point}
Table~\ref{tab:detectors} retains every target seed and the failed validation cases.
The bounded CICIoT2023 redesign failed the prespecified validation criterion for all three primary seeds, with macro-F1 values of 0.7101, 0.7080 and 0.7073. Its secondary MLP achieved 0.6677. Under the stopping rule, CICIoT2023 production disclosure evaluation was discontinued after this single redesign cycle. Both original and redesigned validation results are retained. The disclosure experiments therefore proceed on the qualified N-BaIoT and TON\_IoT primary detectors and the qualified N-BaIoT secondary detector.
\begin{table}[htbp]
\centering
\small
\caption{Detector quality and validation-gate status for the specified runs. Test scores are reported only for eligible detectors.}
\label{tab:detectors}
\begin{tabular}{lllrrrr}
\hline
Corpus & Design & Model & Seed & Val. F1 & Test F1 & Test FPR \\
\hline
CICIoT2023 & Original & XGB & 2026 & 0.6801 & -- & -- \\
CICIoT2023 & Original & XGB & 2027 & 0.6826 & -- & -- \\
CICIoT2023 & Original & XGB & 2028 & 0.6812 & -- & -- \\
N-BaIoT & Original & XGB & 2026 & 0.9999 & 0.9999 & 0.0098 \\
N-BaIoT & Original & XGB & 2027 & 0.9999 & 0.9999 & 0.0095 \\
N-BaIoT & Original & XGB & 2028 & 0.9999 & 0.9999 & 0.0097 \\
TON\_IoT & Original & XGB & 2026 & 0.9632 & 0.9581 & 0.0131 \\
TON\_IoT & Original & XGB & 2027 & 0.9632 & 0.9581 & 0.0131 \\
TON\_IoT & Original & XGB & 2028 & 0.9632 & 0.9581 & 0.0131 \\
CICIoT2023 & Original & MLP & 2026 & 0.6229 & -- & -- \\
N-BaIoT & Original & MLP & 2026 & 0.9994 & 0.9994 & 0.0099 \\
TON\_IoT & Original & MLP & 2026 & 0.7757 & -- & -- \\
CICIoT2023 & Redesign & XGB & 2026 & 0.7101 & -- & -- \\
CICIoT2023 & Redesign & XGB & 2027 & 0.7080 & -- & -- \\
CICIoT2023 & Redesign & XGB & 2028 & 0.7073 & -- & -- \\
CICIoT2023 & Redesign & MLP & 2026 & 0.6677 & -- & -- \\
\hline
\end{tabular}
\end{table}

\begin{figure}[tbp]
\centering
\includegraphics[width=\linewidth]{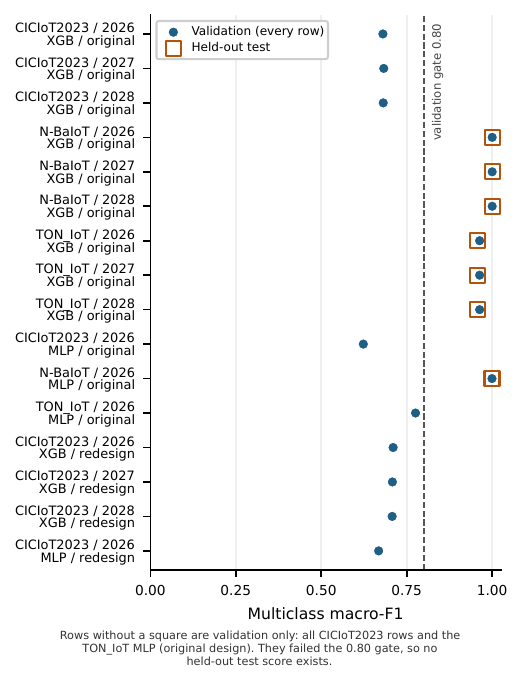}
\caption{Detector macro-F1 by corpus, seed and design. The dashed line marks the prespecified 0.80 validation gate. Open squares denote held-out test scores for eligible models; failed CICIoT2023 and TON\_IoT secondary candidates have no test score.}
\label{fig:detector-gate}
\end{figure}

Figure~\ref{fig:detector-gate} shows the unchanged quality gate alongside the original and redesigned validation scores. Test points appear only for models that passed validation.
The original TON\_IoT MLP also failed the quality gate, with a validation macro-F1 of 0.7757. The three primary TON\_IoT models use the entire eligible target fitting pool, which is smaller than the fitting cap. Their fitting identities, selected configuration and held-out confusion matrices are identical across seeds. This observed deterministic replication is retained in the table. Because the eligible target fitting pool holds 44,154 records against a cap of 200,000, the three seeds do not vary the fitted detector; TON\_IoT intervals therefore describe evaluation resampling and are not independent replications of the detector. Recipient sampling and noise generation continue to use their specified seed conditions.

\subsection{Identity and useful payloads (RQ1 and RQ4)}
For the compact $k=5,b=8$ release, generic-cohort triage agreement is 1.000 in all three primary N-BaIoT runs and 0.994--0.995 in TON\_IoT. All six satisfy the prespecified lower-confidence-bound agreement criterion. The compact payload is 16 bytes for either schema, compared with 462 bytes for the full N-BaIoT reference and 310 bytes for TON\_IoT.
Its top-five support Jaccard is 1.000 in all six generic cohorts, while mean top-ten Kendall agreement ranges from 0.877 to 0.880, with both measures defined on all 2,000 observations per case. These endpoints measure the specified support and ranking comparisons, rather than equality of full attribution values.
The full-reference action distribution is strongly imbalanced for N-BaIoT. In its generic primary evaluation cohorts, the proxy selects rate limiting for 99.75--100\% of alerts across the three seeds. TON\_IoT has a more varied distribution of rate limiting, port blocking and escalation. Consequently, the N-BaIoT agreement endpoint has limited ability to distinguish informative triage from consistency with a dominant proxy action. The measured reference counts fix that limit: a release returning rate limiting for every alert would agree with the full reference on 1,996 of 2,000 alerts in seed 2026, 2,000 of 2,000 in seed 2027 and 1,995 of 2,000 in seed 2028, corresponding to agreement fractions of 0.998, 1.000 and 0.9975, without transmitting explanation bytes. The 1.000 agreement of the compact release in those cohorts therefore does not separate it from a constant action. On TON\_IoT the dominant action covers 0.556--0.568 of full-reference alerts, so the compact release's 0.994--0.995 exceeds what a constant action would reach. We retain the frozen agreement criterion and report the action-confusion distributions alongside it. This endpoint measures agreement with a deterministic triage proxy on emitted alerts. It does not measure incident-response effectiveness, which would require analyst behaviour, containment outcomes or time-to-resolution data that this study does not collect.
\begin{table}[htbp]
\centering\small
\caption{Known-device inference for prespecified payload comparisons in completed cases. Balanced accuracy is reported by recipient family using the vector alone. Triage is measured on the same identity evaluation cohort.}
\label{tab:identity-comparisons}
\begin{tabular}{llrrrrrr}
\hline
Track & Seed & $k,b$ & Bytes & Triage & LR & RF & MLP \\
\hline
XGB & 2026 & $0,0$ & 0 & 0.060 & 0.111 & 0.111 & 0.111 \\
XGB & 2026 & $5,8$ & 16 & 0.999 & 0.683 & 0.791 & 0.647 \\
XGB & 2026 & $115,32$ & 462 & 1.000 & 0.790 & 0.883 & 0.811 \\
XGB & 2027 & $0,0$ & 0 & 0.002 & 0.111 & 0.111 & 0.111 \\
XGB & 2027 & $5,8$ & 16 & 1.000 & 0.684 & 0.834 & 0.600 \\
XGB & 2027 & $115,32$ & 462 & 1.000 & 0.800 & 0.927 & 0.739 \\
XGB & 2028 & $0,0$ & 0 & 0.037 & 0.111 & 0.111 & 0.111 \\
XGB & 2028 & $5,8$ & 16 & 0.999 & 0.504 & 0.771 & 0.461 \\
XGB & 2028 & $115,32$ & 462 & 1.000 & 0.725 & 0.856 & 0.669 \\
MLP & 2026 & $0,0$ & 0 & 0.056 & 0.111 & 0.111 & 0.111 \\
MLP & 2026 & $5,8$ & 16 & 1.000 & 0.696 & 0.712 & 0.621 \\
MLP & 2026 & $115,32$ & 462 & 1.000 & 0.526 & 0.754 & 0.603 \\
\hline
\end{tabular}
\end{table}

In the primary vector-only condition, the random forest recipient attains known-device balanced accuracy of 0.856--0.927 with the full payload across the three seeds. Its class-only comparator attains 0.217--0.218. With $k=5,b=8$, the measured payload size decreases from 462 to 16 bytes, and the random forest's observed balanced accuracy is 0.771--0.834. Table~\ref{tab:identity-comparisons} reports the corresponding logistic and MLP recipients, including their lower scores and variation across seeds. These estimates concern emitted alerts from the unambiguous known-device population. The empty release fixes what the recipient pipeline contributes without a payload: its vector-only balanced accuracy is 0.111 in all three primary seeds, equal to balanced chance for nine devices.

\begin{figure}[tbp]
\centering
\includegraphics[width=\linewidth,height=0.85\textheight,keepaspectratio]{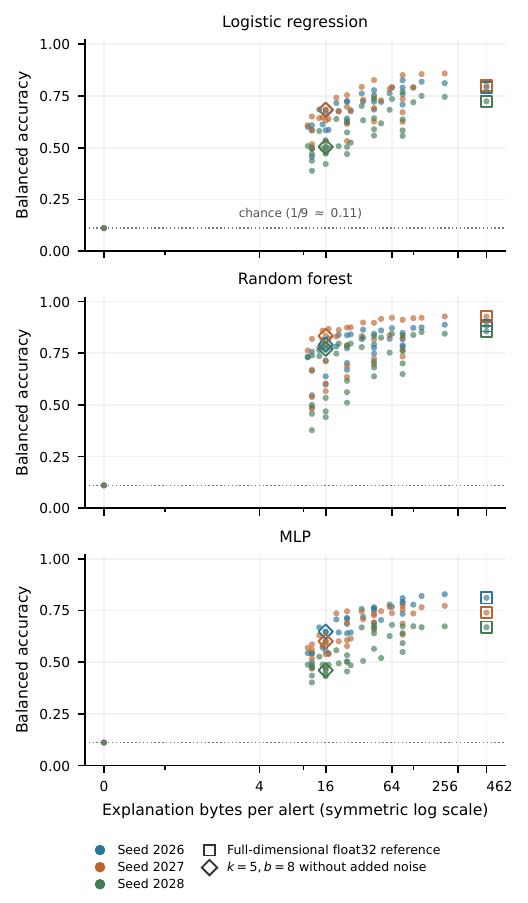}
\caption{Primary N-BaIoT known-device inference from the vector alone. Each panel includes all 37 policies for each seed; overlapping points are retained. Outlined squares identify the full-dimensional float32 reference and diamonds identify $k=5,b=8$ without added noise. The dotted line is balanced chance for nine devices. Points are estimates; paired uncertainty and class-only comparisons are reported separately.}
\label{fig:known-device-payload}
\end{figure}

In the joint class-plus-payload condition, the full-payload random forest improves on its class-only comparator in all three seeds. The smallest lower bound of the pointwise paired capture-bootstrap intervals for that improvement is 0.443. This supports the presence of predictive information beyond the released attack family in the tested population. The interpretation remains conditional on the recorded capture conditions and the nine devices represented in the reference and evaluation cohorts.
For the same random forest, descriptive top-five device accuracy is 0.9925--0.9965 with the full vector and 0.9900--0.9905 with the compact vector, compared with 0.8100--0.8200 for class-only access. These ranking estimates complement the primary balanced top-one comparisons.
Figure~\ref{fig:known-device-payload} shows the entire primary known-device policy grid for each recipient family, preserving all three seed conditions.
The random forest also classifies the three synthetic device-group labels, with full-payload vector-only balanced accuracy of 0.891--0.957 and compact-payload accuracy of 0.838--0.915 across the three groupings and three detector seeds. Its class-only range is 0.383--0.495. All nine full-reference joint-access increments have positive pointwise paired interval lower bounds, with the smallest lower bound 0.285. These are alternative labels on the same known-device evaluation observations, not independent organizational replications or evidence of geographic inference.

Two limits bound how far the identity result extends. CICIoT2023 was excluded by its detector gate before any disclosure run, and the TON\_IoT subset carries no device or site labels, so known-device inference is measured on N-BaIoT alone; the secondary design changes detector and explainer on that same corpus and reproduces the result rather than extending it. Within the corpus, the identity cohorts are drawn from the 611,623 deduplicated groups that carry a single device label, 24.6\% of the 2,482,676 retained groups, so the estimates describe that population rather than the corpus as a whole.

The identity intervals resample capture files rather than individual records, so they allow for dependence among observations recorded together, but they do not separate device identity from the capture conditions under which each device was recorded. Both N-BaIoT detectors also reach held-out macro-F1 of 0.999, so the measured attribution geometry comes from a near-separable detector on a corpus whose nine devices are recorded in separate capture files. This design cannot tell how much of the recoverable device information is a property of the devices and how much is a property of those campaigns.
The actual noise calibration also has limited coordinate support. Across the three primary reference cohorts, 66--75 of 115 N-BaIoT coordinates and 42 of 77 TON\_IoT coordinates have zero median absolute deviation. These coordinates receive no added noise at any multiplier. The counts describe the calibrated mechanism; they do not establish that every zero-scale coordinate carries useful recipient information.

Applying the frozen margins descriptively, 28 of the 37 policies satisfy the same-cohort triage lower-bound criterion in every primary N-BaIoT seed. The identity cohort carries a less dominant action distribution than the generic cohorts, with a constant rate-limiting release agreeing on 0.940, 0.998 and 0.9625 of its alerts, so this criterion separates a little more, although a constant action would still meet its point form in two of the three seeds. None simultaneously has a paired known-device increment upper bound at or below 0.02 for the logistic or random forest recipient in every seed. For those recipients, only the empty release satisfies the increment criterion across seeds, and it fails the utility criterion. Thus the finite tested grid supplies no qualifying joint policy for these identity conditions. This is an observed trade-off failure within the tested design, not an impossibility result or a formal privacy bound.

\subsection{Membership inference (RQ2)}
\begin{figure}[tbp]
\centering
\includegraphics[width=\linewidth]{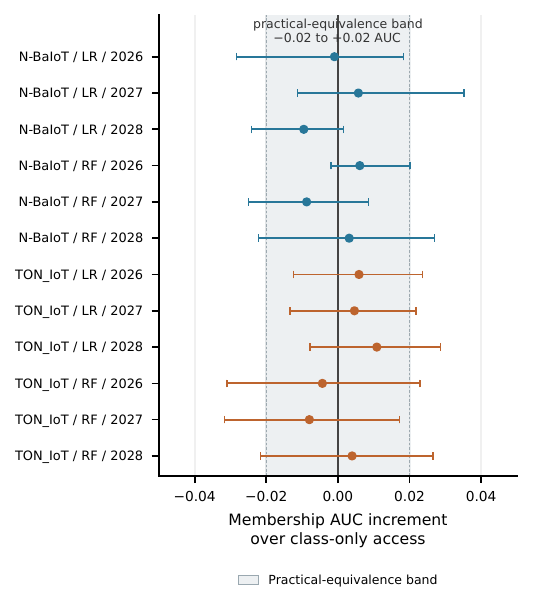}
\caption{Full-reference membership AUC increment over class-only access for primary N-BaIoT and TON\_IoT targets. LR is logistic regression and RF is random forest. Bars are pointwise 95\% paired capture-bootstrap intervals. The shaded $[-0.02,0.02]$ band is a practical-equivalence criterion; interval overlap with the band is insufficient to establish equivalence.}
\label{fig:membership-increment}
\end{figure}

Supplementary Table~S1 reports the prespecified payload comparisons for membership inference, with separate class-only increments for each recipient family.
For the N-BaIoT primary full-payload condition, the logistic and random forest membership recipients have ROC AUC values of 0.490--0.506 across the three seeds. This contrasts with the substantially higher known-device inference scores under the same detector design. The two tasks concern different protected information and different evaluation populations; weak observed membership inference does not establish that the explanation channel is uninformative or that membership inference with other learners would fail.
The corresponding full-payload TON\_IoT AUC range is 0.492--0.511. All twelve full-reference class-plus-payload comparisons across the two corpora, three seeds and two recipient families have pointwise paired AUC-increment intervals containing zero. Their intervals are not confined to the prespecified practical-equivalence band. The absence of a detected increment therefore does not certify negligible membership disclosure. The TON\_IoT threshold-calibration shadow supplies 701 independent nonmember observations in each seed, below the required 2,000, so the low-FPR endpoint is unavailable despite adequate target support.
Figure~\ref{fig:membership-increment} displays these twelve full-reference increments and their pointwise paired intervals against the prespecified practical-equivalence band.
Across the complete primary grid, 444 correlated joint-access policy/family/seed comparisons have AUC values from 0.481 to 0.522. Ten pointwise increment intervals lie above zero and one below. The secondary grid adds 74 comparisons, AUC 0.464--0.565, with five positive and two negative pointwise intervals. These are exploratory, unadjusted comparisons on repeated cohorts and policies; the isolated intervals do not establish confirmed discoveries or a privacy guarantee. The full-reference comparisons above retain their separate prespecified interpretation.
Table~\ref{tab:membership-operating-points} reports the supported full-reference operating points and their pointwise capture-bootstrap intervals. The independently shadow-calibrated 1\% threshold does not transfer uniformly: logistic regression has target false-positive rates of 0, 0.073 and 0.223 across N-BaIoT seeds 2026--2028, whereas the corresponding random-forest rates are 0, 0.005 and 0. The 2027 and 2028 logistic intervals are [0.0104, 0.1708] and [0.1226, 0.3649]. Target empirical ROC true-positive rates (TPR) at or below 1\% FPR range from 0 to 0.013 across these six conditions. These fixed-threshold estimates expose a calibration-transfer problem, not an operational 1\% FPR guarantee; their intervals condition on the fitted recipients and shadow-calibrated thresholds.
\begin{table}[htbp]
\centering\small\setlength{\tabcolsep}{4pt}
\caption{Primary N-BaIoT full-reference joint-access membership operating points. Brackets give pointwise 95\% capture-bootstrap intervals. Transferred rates hold the shadow-calibrated threshold fixed; the last column is the target empirical ROC summary at FPR at most 1\%. Every point satisfies the frozen calibration/target negative-support minimum.}\label{tab:membership-operating-points}
\begin{tabular}{rlrrr}
\hline
Seed & Recipient & Transferred FPR & Transferred TPR & ROC TPR $\leq1\%$ \\
\hline
2026 & LR & \shortstack{0.0000\\{\scriptsize [0.0000, 0.0000]}} & \shortstack{0.0000\\{\scriptsize [0.0000, 0.0000]}} & \shortstack{0.0065\\{\scriptsize [0.0017, 0.0167]}} \\
2026 & RF & \shortstack{0.0000\\{\scriptsize [0.0000, 0.0000]}} & \shortstack{0.0000\\{\scriptsize [0.0000, 0.0000]}} & \shortstack{0.0050\\{\scriptsize [0.0027, 0.0124]}} \\
2027 & LR & \shortstack{0.0730\\{\scriptsize [0.0104, 0.1708]}} & \shortstack{0.0850\\{\scriptsize [0.0132, 0.1898]}} & \shortstack{0.0000\\{\scriptsize [0.0000, 0.0133]}} \\
2027 & RF & \shortstack{0.0050\\{\scriptsize [0.0000, 0.0128]}} & \shortstack{0.0045\\{\scriptsize [0.0000, 0.0122]}} & \shortstack{0.0070\\{\scriptsize [0.0032, 0.0161]}} \\
2028 & LR & \shortstack{0.2230\\{\scriptsize [0.1226, 0.3649]}} & \shortstack{0.2105\\{\scriptsize [0.1144, 0.3430]}} & \shortstack{0.0000\\{\scriptsize [0.0000, 0.0000]}} \\
2028 & RF & \shortstack{0.0000\\{\scriptsize [0.0000, 0.0000]}} & \shortstack{0.0000\\{\scriptsize [0.0000, 0.0000]}} & \shortstack{0.0130\\{\scriptsize [0.0066, 0.0183]}} \\
\hline
\end{tabular}
\end{table}

\paragraph{Size-matched membership assessment}
The frozen design fitted each shadow on at most 80{,}000 records while the target used 200{,}000, and calibrated the 1\% operating point on a held-out shadow before transferring it. Each shadow pool supplies 3.84\% of outer training, so shadow fitting size is bounded by the pool rather than by the cap: 66{,}779 to 67{,}263 records on N-BaIoT. We therefore refitted the target at 66{,}779 records, the smallest of the five shadow fitting pools, refitted the five shadows at their full pool size with the unchanged detector family, selection grid and partition rule, and recalibrated the 1\% operating point inside the target by five-fold capture-level cross-fitting. The refitted shadows reproduce the frozen run exactly, with identical selected configurations and identical validation macro-F1, so only the fitting size changed. Target and shadow detectors are now matched in fitting size, and the membership attacker is trained on shadows whose overfitting behaviour resembles the target's.
Matching size does not change the discrimination result. Across the 37 policies and two recipient families, matched-size ROC AUC is 0.488--0.520 with a median of 0.500, and class-only access gives exactly 0.500 in all 74 comparisons. The near-chance AUC of the frozen design is therefore not an artefact of the size mismatch.
The operating point behaves differently. The transferred threshold produces target false-positive rates from 0 to 0.775 with a median of 0.026, exceeding 0.10 in 21 of 74 comparisons and 0.20 in 15, whereas the in-target cross-fitted rate has a median of 0.012 and sits at or below 0.02 in 66 of 74, with a cross-fitted true-positive rate at or below 0.05 in 73 of 74. The transferred-threshold anomaly reported above is thus calibration transfer rather than membership leakage: when the threshold is estimated on held-out folds of the target's own nonmembers, the operating point returns to nominal and detection stays at chance.
The residual is not zero. In eight comparisons the cross-fitted rate exceeds 0.02, and in each of them the excess is confined to a single evaluation fold, at 9.75--13.75\% in seven and 60.5\% in one, so the pooled rate absorbs a fold-level shift that the five-fold procedure does not remove. The matched-size arm covers N-BaIoT only: the equivalent matched size on TON\_IoT is approximately 2{,}800 records, below the detector quality gate, so that corpus remains descriptive. These results characterise the tested access conditions and populations; they are not a formal privacy bound.
\begin{table}[htbp]
\centering\small\setlength{\tabcolsep}{5pt}
\caption{Size-matched N-BaIoT membership operating points, seed 2026. The target and all five shadow detectors are fitted on 66{,}779 records. Transferred rates hold the shadow-calibrated threshold; cross-fitted rates estimate the 1\% threshold inside the target by five-fold capture-level cross-fitting, with pointwise 95\% capture-bootstrap intervals in brackets and folds and thresholds held fixed. Class-only access gives AUC exactly 0.500 in every condition and is omitted.}
\label{tab:membership-matched}
\begin{tabular}{lrrrr}
\hline
 & \multicolumn{2}{c}{Full reference} & \multicolumn{2}{c}{Compact $k{=}5,b{=}8$} \\
\cline{2-5}
 & LR & RF & LR & RF \\
\hline
Transferred FPR & 0.0000 & 0.0000 & 0.0740 & 0.4835 \\
Transferred TPR & 0.0000 & 0.0000 & 0.0710 & 0.4975 \\
Cross-fitted FPR & \shortstack{0.0100\\{\scriptsize [0.0005, 0.0280]}} & \shortstack{0.0200\\{\scriptsize [0.0000, 0.0559]}} & \shortstack{0.0135\\{\scriptsize [0.0027, 0.0360]}} & \shortstack{0.0005\\{\scriptsize [0.0000, 0.0020]}} \\
Cross-fitted TPR & \shortstack{0.0080\\{\scriptsize [0.0004, 0.0246]}} & \shortstack{0.0165\\{\scriptsize [0.0005, 0.0464]}} & \shortstack{0.0130\\{\scriptsize [0.0013, 0.0379]}} & \shortstack{0.0000\\{\scriptsize [0.0000, 0.0000]}} \\
ROC TPR $\leq1\%$ & \shortstack{0.0095\\{\scriptsize [0.0023, 0.0127]}} & \shortstack{0.0080\\{\scriptsize [0.0046, 0.0194]}} & \shortstack{0.0090\\{\scriptsize [0.0049, 0.0169]}} & \shortstack{0.0000\\{\scriptsize [0.0000, 0.0000]}} \\
ROC AUC & 0.5013 & 0.4884 & 0.5006 & 0.5045 \\
\hline
\end{tabular}
\end{table}

\subsection{Reconstruction and numerical interpretation (RQ3)}
The reconstruction arm is reported as a numerical limitation of the fixed procedure, and not as evidence that original traffic features are recovered; we state what the estimates can and cannot support before reporting them. The primary N-BaIoT seed-2026 result exposes a limitation of fit-only standardization. Its full-payload standardized MAE and reference-mean baseline MAE are both approximately $6.978\times10^{38}$, with RMSE $3.341\times10^{41}$. An aggregate diagnostic reproduced the baseline errors from the unchanged reference and evaluation inputs. The reference-fit scale for \emph{HpHp\_L5\_covariance} is approximately $1.628\times10^{-40}$, while its evaluation maximum is approximately $2.609\times10^4$. That coordinate contributes more than 99.9\% of the standardized absolute error.

These errors are retained under the frozen scaling rule. The reported paired MAE improvement is an absolute standardized difference averaged within records, rather than a proportional error reduction. For extreme observations, subtracting nearly equal floating-point errors can also lose small improvements. A positive paired increment therefore cannot establish practically accurate reconstruction in this case. We report absolute errors and baseline errors alongside the increment and avoid treating the latter alone as a measure of reconstruction quality.
Table~\ref{tab:reconstruction-comparisons} reports the empty, compact and full-reference reconstruction comparisons for each completed case. The complete aggregates also retain RMSE, reference-mean baseline errors and categorical field accuracy where applicable.
\begingroup\small
\begin{longtable}{llrrrr}
\caption{Reconstruction for the prespecified empty, compact and full references. Case identifies corpus (NBa: N-BaIoT; TON: TON\_IoT) and target model. MAE is in reference-standardized coordinates; $\Delta$ is the paired absolute improvement over the reference-fitting mean baseline, with its pointwise 95\% interval. Extreme seed-2026 N-BaIoT scaling requires the interpretation in the text.}\label{tab:reconstruction-comparisons}\\
\hline
Case & Seed & $k,b$ & MAE & $\Delta$MAE & Interval \\
\hline\endfirsthead
\multicolumn{6}{l}{Table \thetable{} continued}\\
\hline
Case & Seed & $k,b$ & MAE & $\Delta$MAE & Interval \\
\hline\endhead
NBa/XGB & 2026 & $0,0$ & $6.98\times10^{38}$ & 0.000 & [0.000, 0.000] \\
NBa/XGB & 2026 & $5,8$ & $6.98\times10^{38}$ & 0.450 & [0.420, 0.482] \\
NBa/XGB & 2026 & $115,32$ & $6.98\times10^{38}$ & 0.479 & [0.446, 0.512] \\
NBa/XGB & 2027 & $0,0$ & 0.672 & 0.000 & [0.000, 0.000] \\
NBa/XGB & 2027 & $5,8$ & 0.298 & 0.374 & [0.334, 0.415] \\
NBa/XGB & 2027 & $115,32$ & 0.227 & 0.445 & [0.400, 0.481] \\
NBa/XGB & 2028 & $0,0$ & 0.583 & 0.000 & [0.000, 0.000] \\
NBa/XGB & 2028 & $5,8$ & 0.163 & 0.421 & [0.385, 0.455] \\
NBa/XGB & 2028 & $115,32$ & 0.128 & 0.455 & [0.393, 0.498] \\
TON/XGB & 2026 & $0,0$ & 0.239 & 0.000 & [0.000, 0.000] \\
TON/XGB & 2026 & $5,8$ & 0.111 & 0.128 & [0.121, 0.135] \\
TON/XGB & 2026 & $77,32$ & 0.160 & 0.079 & [0.006, 0.119] \\
TON/XGB & 2027 & $0,0$ & 0.215 & 0.000 & [0.000, 0.000] \\
TON/XGB & 2027 & $5,8$ & 0.083 & 0.132 & [0.126, 0.139] \\
TON/XGB & 2027 & $77,32$ & 0.133 & 0.082 & [0.035, 0.109] \\
TON/XGB & 2028 & $0,0$ & 0.218 & 0.000 & [0.000, 0.000] \\
TON/XGB & 2028 & $5,8$ & 0.095 & 0.122 & [0.116, 0.130] \\
TON/XGB & 2028 & $77,32$ & 2.920 & -2.702 & [-8.279, 0.102] \\
NBa/MLP & 2026 & $0,0$ & $1.84\times10^{12}$ & 0.000 & [0.000, 0.000] \\
NBa/MLP & 2026 & $5,8$ & $1.84\times10^{12}$ & 0.412 & [0.376, 0.455] \\
NBa/MLP & 2026 & $115,32$ & $1.84\times10^{12}$ & 0.440 & [0.415, 0.473] \\
\hline
\end{longtable}
\endgroup

Reconstruction performance is not monotone in payload size. In TON\_IoT seed 2028, the full-reference Ridge has a standardized MAE of 2.920, compared with 0.095 for the compact release, and its paired improvement interval includes zero. This is a result for the fixed reconstruction procedure. It does not establish that the larger payload contains less information.

\subsection{Conditional surrogate fidelity (RQ3)}
Supplementary Table~S2 retains every acquisition budget and both surrogate families for full-payload acquisition, with feature-and-class-only and permuted-payload controls. At budget 2,000, XGBoost surrogate agreement is 0.995--1.000 for N-BaIoT, but its increment over feature-and-class-only imitation ranges from $-0.005$ to 0.002. In TON\_IoT, the corresponding agreement is 0.959--0.965 and every observed increment is negative, ranging from $-0.012$ to $-0.0065$. High imitation agreement therefore cannot by itself be attributed to the acquired explanations. The MLP surrogate at the same budget shows small positive increments on TON\_IoT instead, but its matched permuted control reaches comparable agreement (0.885 against 0.889 in seed 2026 at budget 2,000), so those gains track the auxiliary feature construction rather than the acquired payload.

The MLP surrogate estimates vary across seeds and acquisition budgets. They do not provide a uniform benefit from the explanation-predicted representation, and the permuted control is necessary to interpret changes caused by the auxiliary feature construction. In N-BaIoT seed 2028 at budget 500, the cross-fitted and permuted XGBoost conditions are numerically unsupported for all 36 nonempty policies. These 72 cells share the same case and acquisition budget; they are retained without scores and are not independent numerical-failure replications. No replacement fits were introduced.

\subsection{Aggregate coordinate sensitivity (RQ3)}
Under the bounded transformation, primary N-BaIoT detection fractions are unchanged across the entire policy grid for both payload-selected and matched random coordinates. For TON\_IoT, the descriptive grid ranges extend from zero change to a decrease of 2.86 percentage points for payload-selected coordinates and 0.75 percentage points for matched random coordinates. These are separate comparisons with the unchanged observations, not a confidence interval for the difference between selection rules. Actual changed-coordinate and unchanged-observation counts are retained for each policy. The result concerns abstract edits to precomputed representations and does not establish feasible traffic modification or operational evasion.

\subsection{Secondary model and explanation sensitivity}
In the secondary N-BaIoT known-device cohort, the random forest recipient has a vector-only balanced accuracy of 0.754 with the full MLP/KernelSHAP payload and 0.712 with $k=5,b=8$, compared with 0.214 for class-only access. The full-reference joint-access increment is 0.569, with a paired interval of [0.375, 0.680]; the compact increment is 0.505 [0.309, 0.612]. Compact-payload proxy agreement on that same cohort is 1.000. Thus known-device information beyond the released class remains measurable under the second model/explainer design. Because the predictor, the explainer and the reference-dependent noise scale change together in this design, the result cannot be attributed to any one of those components; it shows that the disclosure survives a different configuration. This is a single-seed sensitivity result on 500 evaluation observations, not statistical equivalence with the primary design. Table~\ref{tab:identity-comparisons} also retains the secondary logistic and MLP recipients.
For 200 fixed N-BaIoT evaluation alerts, the two KernelSHAP estimation seeds produce a mean absolute attribution difference of 0.1322 and a root mean squared difference of 0.1794 in logit-contribution units. Their mean top-ten Jaccard is 0.7921 and Kendall's $\tau_b$ is 0.7084, both defined for all 200 observations. The two full-payload estimates yield proxy agreement 0.985. These comparisons hold the detector, background and observations fixed and vary the estimator seed. They quantify this finite repeat comparison rather than the full distribution of estimator variability.
All 115 secondary reference coordinates have positive MAD scales, compared with 40--49 in the primary N-BaIoT cases. Thus the same nominal noise multiplier operates on different coordinate support in the two designs; it does not define a matched perturbation in absolute attribution units.
Secondary full-payload joint-access membership AUC is 0.525 for logistic regression and 0.514 for random forest. Their increments are 0.025 [\mbox{$-0.025$}, 0.062] and 0.014 [\mbox{$-0.028$}, 0.049], respectively; both intervals contain zero and neither establishes practical equivalence. Low-FPR assessment is unavailable with 250 calibration and 500 target negatives. Full-payload standardized reconstruction MAE is $1.837\times10^{12}$ against an almost identical mean baseline. Its paired absolute improvement, 0.440 [0.415, 0.473], must not be read as a proportional reduction.
For the secondary full-reference conditional surrogate at acquisition budgets 100 and 500, XGBoost recipient agreement is 0.978 and 0.988. Its cross-fitted increment over feature-and-class imitation is 0 and 0.004; both paired intervals include zero. The MLP recipient agrees on 0.970 and 0.988, with increments 0.008 and 0.002. Its intervals are [\mbox{$-0.006$}, 0.026] and [0, 0.008]. The matched permuted controls and all budgets are retained in Supplementary Table~S2. None of these comparisons shows a strictly positive interval lower bound for an explanation-specific gain. Across all 37 secondary sensitivity policies and both coordinate counts and selection conditions, the aggregate detection fraction on 499 originally alerted malicious observations changes by zero. This bounded feature-space observation does not establish feasible traffic evasion or its absence.

The approved numerical audit compared all 2,294 random-forest identity and membership records with their original parallel-prediction results. Seventy-two records changed in at least one measured field, while all 4,070 non-random-forest records remained identical. The largest balanced-accuracy point change is 0.00194, in one secondary vector-only policy where one of 500 decisions changed; its paired interval lower bound moved by 0.00454. Original outputs remain preserved. These differences require the corrected summaries, rather than the unsaved original probability arrays, for reproducible downstream intervals and policy comparisons.

\subsection{Measured computational cost}
All seven eligible cases completed three host and three validated Windows-proxy timing repeats. Table~\ref{tab:cost-comparisons} reports medians of the three per-repeat request medians. For the secondary MLP/KernelSHAP case, the compact $k=5,b=8$ request takes 422.0 ms on the host and 3,600.3 ms under the proxy, compared with 441.2 and 3,906.0 ms for its full-dimensional reference. Its empty request takes 0.282 and 0.393 ms, respectively. The compact release reduces transmitted bytes but retains full attribution generation. Primary XGBoost costs vary across corpora and seeds; the TON\_IoT seed-2026 proxy compact and full request medians are 201.3 and 120.6 ms, respectively, illustrating that a smaller serialized payload need not yield a smaller measured request time. These descriptive timings are not a physical gateway benchmark. Three attempted proxy starts failed the unchanged premeasurement CPU validation during host contention and were logged without producing timing records; later attempts passed under the same settings.
\begin{table}[htbp]
\centering\small\setlength{\tabcolsep}{3pt}
\caption{Measured warm request cost in milliseconds for every available three-repeat condition set. Each entry is the median of three fresh-process repeat medians. Empty, compact and full columns are direct combined request timings; SHAP is the separately measured full-attribution stage. Each repeat uses the same 32 primary or five secondary observations. Proxy denotes the verified Windows affinity/hard-cap condition.}\label{tab:cost-comparisons}
\begin{tabular}{ll l rrrr}
\hline
Case & Seed & CPU & Empty & Compact & Full & SHAP \\
\hline
NBa/XGB & 2026 & Host & 0.594 & 2.581 & 2.464 & 1.866 \\
NBa/XGB & 2026 & Proxy & 1.803 & 8.169 & 7.901 & 6.079 \\
NBa/XGB & 2027 & Host & 1.785 & 7.687 & 7.472 & 6.385 \\
NBa/XGB & 2027 & Proxy & 2.020 & 9.620 & 9.496 & 7.353 \\
NBa/XGB & 2028 & Host & 1.461 & 6.809 & 6.626 & 5.251 \\
NBa/XGB & 2028 & Proxy & 2.126 & 9.703 & 9.522 & 7.376 \\
TON/XGB & 2026 & Host & 3.647 & 34.440 & 33.914 & 30.646 \\
TON/XGB & 2026 & Proxy & 5.778 & 201.316 & 120.645 & 153.873 \\
TON/XGB & 2027 & Host & 1.666 & 15.280 & 15.734 & 13.751 \\
TON/XGB & 2027 & Proxy & 1.958 & 32.368 & 15.988 & 13.293 \\
TON/XGB & 2028 & Host & 1.621 & 14.963 & 14.660 & 13.312 \\
TON/XGB & 2028 & Proxy & 1.383 & 14.383 & 13.667 & 11.753 \\
NBa/MLP & 2026 & Host & 0.282 & 422.039 & 441.221 & 410.510 \\
NBa/MLP & 2026 & Proxy & 0.393 & 3600.331 & 3905.963 & 4082.314 \\
\hline
\end{tabular}
\end{table}

\section{Discussion}
\subsection{Disclosure depends on the information target}
The N-BaIoT primary results show why explanation disclosure cannot be summarized by one privacy score. Known-device inference extracts information beyond the emitted attack family, whereas the tested full-payload membership recipients have discrimination close to chance. Device identity concerns characteristics of an observed representation; membership concerns whether that representation was used in fitting a particular detector. A release can preserve the former without making the latter readily distinguishable to the specified recipient. Conversely, low membership AUC under these particular learners cannot rule out stronger membership methods or different auxiliary knowledge.

The transferred membership threshold adds a separate operational caution. A nominal 1\% false-positive calibration on an independent shadow cohort yielded substantially higher target false-positive rates for logistic regression in two N-BaIoT seeds. Discrimination, shadow calibration and target operating behaviour must therefore be reported separately; the fixed threshold does not guarantee its nominal rate after transfer.

The compact $k=5,b=8$ payload preserves substantial known-device predictive information in the random forest comparisons. Payload reduction is therefore an engineering property whose confidentiality consequences require measurement. The feature identifiers and low-bit quantization scale are themselves part of the released representation. Evaluating decoded values alone would omit information available to the actual recipient.

The absence of a jointly qualifying policy limits recommendations within this grid, without ruling out other release mechanisms. Nonmonotone reconstruction and surrogate scores are properties of finite recipients, not an information-theoretic ordering of payloads. Dimensionality, auxiliary feature construction and reference support can change how effectively a fixed learner uses the released information.

\subsection{Utility and deployment interpretation}
The strongly dominant N-BaIoT proxy action limits what high triage agreement can show. Preserving a nearly constant action is easier than preserving a varied decision process, and the proxy does not incorporate human judgement, response costs or the consequences of an incorrect action. These measurements support comparisons with the specified full-explanation rule. They do not establish that compressed explanations support useful incident response in deployment. An operational follow-up would require representative analyst tasks and independently assessed response outcomes.

CICIoT2023's failure and the N-BaIoT-only secondary coverage bound the replication claims. Retaining these outcomes prevents an originally broader proposal from appearing fully replicated. The reduced experiment changes predictor and explainer jointly under a smaller budget; it cannot isolate either component's causal effect.

Nonempty payloads are sparsified and quantized after full attribution generation, so fewer wire bytes do not remove that generation cost. The timing design distinguishes full explanation, encoding and direct combined requests. Only the empty policy can avoid attribution generation here; this matters when interpreting communication savings under a CPU constraint.

The reconstruction and surrogate results show why a recipient's absolute score needs a matched reference. Nearly constant reconstruction-reference coordinates can make standardized errors unstable, while high surrogate agreement can already be obtained from acquired features and emitted classes. The retained mean-prediction, imitation and permuted-payload controls prevent these outcomes from being attributed automatically to explanations. Numerical failures also delimit the evaluated procedure: they do not demonstrate an absence of recoverable information.

The secondary known-device result supports the same qualitative concern under MLP/KernelSHAP, but the estimator-repeat comparison shows that the released attribution representation itself varies. Evaluation intervals conditional on one cached estimate do not include that additional source of uncertainty. Broader conclusions would require repeated detectors and attribution estimates under a budget designed for that purpose.

\subsection{Release practice for alert-attached explanations}
Three practices follow from these measurements rather than from a general privacy principle. First, the disclosure boundary is the serialized payload, not the raw flow record: feature identifiers and the quantization scale travel with the values, and a 16-byte release retained most of the known-device inference that the full vector supported. Second, truncation and quantization are not access control; every policy tested here acts through the bytes a recipient actually receives, and none of them moved known-device inference below the equivalence margin in every primary seed. Third, where device confidentiality is a requirement, the tested evidence supports withholding the attribution rather than shrinking it, because the empty release is the only policy in the grid that satisfied the identity-increment margin in every primary seed and it fails the triage criterion by construction. A deployment cannot read its own trade-off from these numbers, since no tested corpus supports the utility and identity endpoints informatively at the same time; it has to measure the protected attribute on its own alert population with its own recipient, and treat the explanation as sensitive data until it does.

\section{Limitations}
Known-device inference is measured on one corpus: CICIoT2023 was excluded by its detector gate before any disclosure run and the TON\_IoT subset carries no device or site labels, so the identity result rests on nine devices in N-BaIoT recorded under one collection protocol. Groups that carry several device labels remain eligible for detector fitting but are excluded from identity evaluation, so the identity estimates describe the unambiguous-label population; both N-BaIoT detectors also reach held-out macro-F1 of 0.999, which places the measured attribution geometry in a near-separable setting.

Inference results depend on the specified auxiliary knowledge, recipient procedures and sample sizes, so low scores cannot establish that stronger recipients would fail; class-only and joint recipients also differ in input dimension. Membership cohorts are class-matched and balanced rather than prevalence-weighted. The frozen design fitted shadows on at most 80,000 records against a 200,000-record target, so a size-matched arm refits the target at 66,779 records, the largest size the five shadow pools can supply; that arm covers N-BaIoT only, and its equivalent on TON\_IoT would fall below the detector quality gate. The shadow-calibrated threshold did not transfer uniformly, and the in-target cross-fitting that replaces it leaves a residual fold-level variation, so the membership arm bounds what was measured rather than establishing confidentiality. Paired intervals condition on the selected detectors, auxiliary fitting observations and cached attributions, and they do not propagate estimator variability through every recipient estimate; the corrected one-thread random-forest scores are reproducible from cached probabilities rather than from the unsaved four-thread arrays.

The secondary experiment varies predictor, explainer and reference-dependent noise scales jointly under one seed; the CICIoT2023 redesign was initiated after observed validation failures; and the numerical, instrumentation and amendment details that condition these results are recorded in the supplementary material.

\section{Conclusion}
An alert-attached attribution is a disclosure channel in its own right, and its size does not bound what it discloses. In the qualified primary experiments, known-device identity remains recoverable beyond the emitted attack class, including from a 16-byte payload, and the secondary MLP/KernelSHAP result supports that concern under its narrower design. Weak observed membership inference provides no corresponding assurance about identity disclosure or other recipients.

The tested policy grid supplies no release meeting both the specified utility and known-device increment criteria across primary seeds for the logistic and random forest recipients. This is a bounded empirical result, not an impossibility theorem. Reconstruction instability, numerical surrogate failures and the matched imitation controls further show why absolute scores and failure coverage must accompany apparent improvements. Failed detector gates also limit the originally proposed corpus coverage.

A defensible release assessment must specify the protected information, recipient access, comparison population and uncertainty. Communication savings alone do not establish confidentiality or lower attribution-generation cost, and consistency with a triage proxy does not establish deployment usefulness. These distinctions are necessary when deciding what an explanation-bearing alert should disclose, and where that assessment cannot be made, the tested evidence supports withholding the attribution rather than shortening it.

\section*{Data and code availability}
The datasets used in this study are publicly available from their original providers: N-BaIoT from the UCI Machine Learning Repository, TON\_IoT from UNSW Canberra, and CICIoT2023 from the Canadian Institute for Cybersecurity. The source code, experimental configurations, result tables and audit scripts that regenerate every number reported here are archived at \url{https://doi.org/10.5281/zenodo.25614488}. The raw corpora are third-party and are not redistributed; the artifact records the exact file fingerprints and the paths at which each corpus must be placed.

\section*{Funding}
This research did not receive any specific grant from funding agencies in the public, commercial, or not-for-profit sectors.

\section*{Declaration of competing interest}
The author declares no known competing financial interests or personal relationships that could have appeared to influence the work reported in this paper.

\section*{Author contributions}
Abdurrahman Tolay: Conceptualization, Methodology, Software, Validation, Formal analysis, Investigation, Data curation, Visualization, Writing---original draft, Writing---review and editing, Project administration.

\section*{Declaration of generative AI and AI-assisted technologies in the manuscript preparation process}
During the preparation of this manuscript, the author used Prism for language checking, editorial refinement, and organization of the \LaTeX{} manuscript. After using this tool, the author reviewed and edited the content as needed and takes full responsibility for the content of the published article.

\bibliographystyle{elsarticle-num}
\bibliography{references}
\end{document}